\PassOptionsToPackage{super}{cite}
\documentclass[11pt,letterpaper]{article}
\usepackage[width=6.65in,top=.88in,bottom=.88in,headheight=15pt,headsep=16pt,footskip=28pt]{geometry}
\usepackage{amsmath,amssymb,bm,graphicx,booktabs,xcolor,caption,fancyhdr,setspace,placeins,cite}
\usepackage{mathptmx}
\DeclareMathAlphabet{\chaincal}{OMS}{cmsy}{m}{n}
\let\mathcal\chaincal
\usepackage[scaled=.94]{helvet}
\ifdefined\FullWidthFigures
  \newcommand{\panelwidth}{\linewidth}
\else
  \newcommand{\panelwidth}{.84\linewidth}
\fi
\definecolor{ink}{HTML}{18354B}
\definecolor{teal}{HTML}{00766F}
\definecolor{link}{HTML}{0058A4}
\usepackage[colorlinks=true,allcolors=link,bookmarksnumbered=true]{hyperref}
\graphicspath{{./}}
\hypersetup{pdfauthor={Wen-de Tian},pdftitle={Conformation and Dynamics of Semiflexible Gaussian Chains with Finite-Range Nonreciprocal Interactions},pdfsubject={Nonreciprocal semiflexible Gaussian chains}}
\newenvironment{acknowledgments}{\section*{Acknowledgments}}{}
\renewcommand{\headrulewidth}{.3pt}
\allowdisplaybreaks[1]
\newcommand{\dd}{\mathrm{d}}

\newcommand{\sgn}{\operatorname{sgn}}
\newcommand{\kt}{k_{\rm B}T}
\newcommand{\rr}{\bm r}

\newcommand{\Rg}{\langle R_g^2\rangle}
\newcommand{\Ree}{\langle R_e^2\rangle}
\makeatletter\renewcommand{\@biblabel}[1]{(#1)}\makeatother
\newcommand{\Th}{\Theta}
\newcommand{\ttan}{\bm t}
\newcommand{\Fnr}{\bm F_{\rm nr}}
\newcommand{\Rh}{\bm R_h}
\newcommand{\Reevec}{\bm R_{\rm e}}
\newcommand{\T}{^{\mathsf T}}
\newcommand{\cm}{\mathrm{cm}}

\newcommand{\calT}{\mathcal T}

\newcommand{\fnr}{\bm f_{\rm nr}}
\newcommand{\dg}{\delta R_g^2}

\newcommand{\lp}{\ell_p}
\newcommand{\fref}[1]{Figure~\ref{#1}}

\begin{document}
\widowpenalty=10000\clubpenalty=10000
\setstretch{1.45}
\fancypagestyle{opening}{\fancyhead{}\renewcommand{\headrulewidth}{0pt}}
\thispagestyle{opening}
\begin{center}

{\LARGE\bfseries\color{ink}Conformation and Dynamics of Semiflexible Gaussian Chains with Finite-Range Nonreciprocal Interactions\par}
\vspace{9pt}
{\large\bfseries Wen-de Tian\textsuperscript{*}}\par
\smallskip
{\small School of Physical Science and Technology, Soochow University, Suzhou 215006, China\par
\textsuperscript{*}Corresponding author. Email \href{mailto:tianwend@suda.edu.cn}{tianwend@suda.edu.cn}\par}
\end{center}
\begin{center}
\includegraphics[width=3.25in,height=1.74in,keepaspectratio]{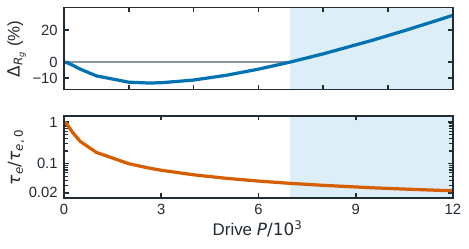}\par
{\footnotesize\sffamily For Table of Contents use only}
\end{center}
\noindent{\large\bfseries\color{ink}Abstract}\par
\noindent How do nonreciprocal interactions acting over a finite distance along a polymer contour affect the conformation and dynamics of the entire chain? We address this question using a generalized Rouse model for an open semiflexible Gaussian chain. We show that finite-range nonreciprocal interactions can enhance tangent correlations between segments separated by contour distances well beyond the interaction range. The competition between this enhancement and the suppression of short-range tangent correlations determines whether the chain contracts or swells. At fixed driving strength and interaction range, increasing the bending rigidity can induce two successive conformational reversals, from contraction to swelling and back to contraction relative to a passive chain of the same rigidity. Varying the interaction range alone can induce multiple reversals. At intermediate rigidity, increasing the driving strength induces a crossover from contraction to swelling, accompanied by a continuous decrease in the correlation times of both the end-to-end vector and the fluctuations in the radius of gyration. Nonreciprocal coupling to faster internal modes shortens the memory of the dominant conformational fluctuation. The same interactions generate a net propulsive force determined by the relative displacement of the two end regions of the chain. Increasing the interaction range can enhance center-of-mass diffusion even as the mean-square propulsive force decreases, because the force remains correlated for longer.

\clearpage
\setstretch{1.24}
\section{Introduction}
The conformation and dynamics of a polymer are closely related through chain connectivity and elasticity. In a semiflexible polymer, bending elasticity maintains correlations between the orientations of neighboring segments, while thermal fluctuations progressively randomize their orientations along the contour. The resulting distribution of orientational correlations determines the size of the polymer coil.\cite{Doi1986,Winkler2003} The same elastic forces that oppose thermal deformations also govern their relaxation.\cite{Brangwynne2007} For a Gaussian polymer with uniform local friction, the modes with the largest equilibrium fluctuations have the longest relaxation times.\cite{Rouse1953} The translational diffusion of the chain, on the other hand, is determined by its total friction and is independent of its internal elastic properties.

Many biological polymers are driven out of thermal equilibrium by processes that continuously consume energy.\cite{Winkler2020} Understanding how such processes modify polymer conformations and dynamics has become a central problem in active polymer physics. Theoretical studies have considered polymers subjected to persistent random forces,\cite{Ghosh2014,Osmanovic2017,Eisenstecken2017} as well as polar polymers propelled along their local tangents.\cite{PhilippsRing2022,PhilippsLinear2022} These studies have revealed a variety of phenomena, including conformational swelling, compaction, accelerated relaxation, and enhanced translational diffusion. The conformational response can depend sensitively on bending rigidity, bond extensibility, and the distribution of activity along the backbone.\cite{Winkler2025,Malgaretti2026}

Activity can also modify the effective interactions between polymer segments. When two interacting segments exchange momentum with a driven environment, the forces they exert on each other need no longer be equal and opposite.\cite{Ivlev2015,Soto2015,Gardi2023} Such nonreciprocal interactions have two consequences for a polymer. They can alter the relative motion of its segments and thereby modify its conformation. They can also generate a net force on the chain, allowing internal conformational fluctuations to contribute to translational diffusion. Both effects originate from the same segment interactions, raising the question of how changes in polymer conformation are related to changes in internal relaxation and overall diffusion.

Recent studies have shown that nonreciprocal interactions can enhance the diffusion of Rouse chains,\cite{Apaza2026} couple elastic deformations,\cite{Scheibner2020} and generate propagating waves in active filaments.\cite{AlIzzi2026,AlIzziPNAS} For polymers with deformation-dependent nonreciprocal interactions, bending rigidity can determine whether the chain swells or contracts.\cite{Anand2026} In our previous work, we developed a generalized Rouse theory relating conformational memory to mechanical response and translational diffusion to fluctuations of the net force.\cite{Tian2026} We also found that a weak nonreciprocal coupling between two prescribed contour modes could reverse the conformational response twice upon increasing the bending rigidity. Whether such reversals arise from interactions between segments over a finite contour distance, and which conformational fluctuations are responsible for them, remain open questions.

Here we address these questions using a generalized Rouse model of an open semiflexible Gaussian chain with finite-range nonreciprocal interactions. We independently vary the bending rigidity, driving strength, and interaction range, keeping the propulsion speed of a straight interior segment fixed when varying the range. We show that the competition between changes in tangent correlations within and beyond the interaction range gives rise to successive reversals of the conformational response. We further show that the chain can swell while losing its conformational memory more rapidly through coupling to faster internal motions. Finally, we identify the relative displacement of two end regions as the conformational variable that determines the net propulsive force and establish how its fluctuations and persistence govern the enhancement of translational diffusion.

\section{Model and Methods}
\subsection{Polymer Model}
\begin{figure*}[!htbp]\centering
\includegraphics[width=\panelwidth]{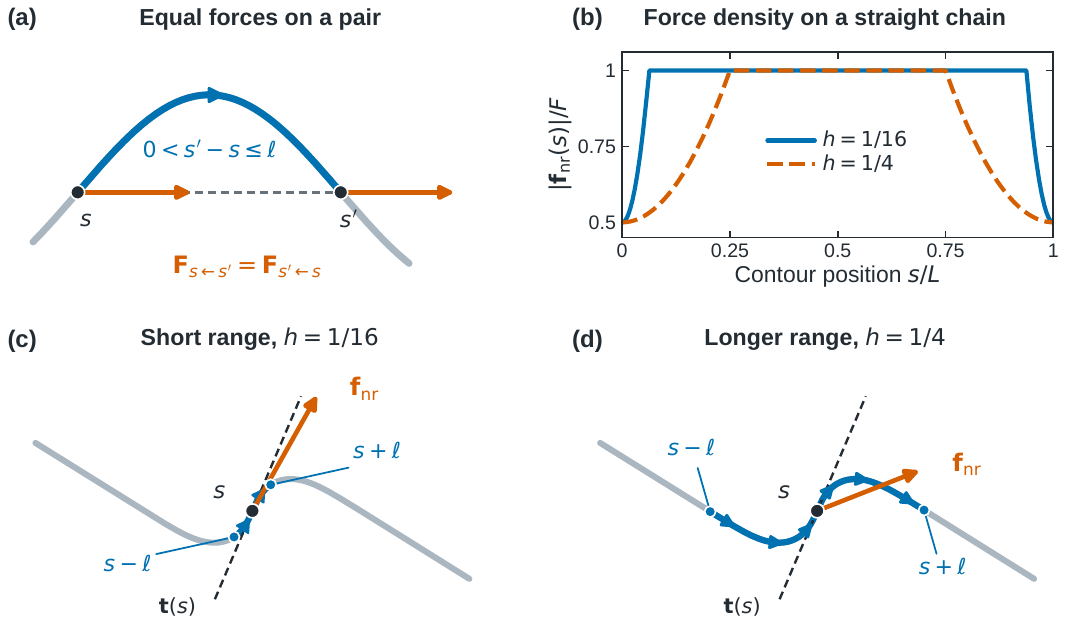}
\caption{\textbf{From pair forces to propulsion along a semiflexible chain.}
(a) The blue arc marks the contour separation $s'-s$. Both segments experience equal forces
(orange) along the straight line from $\rr(s)$ to $\rr(s')$. Blue arrowheads point toward increasing $s$.
(b) On a straight chain the force density falls from $F=f_0\ell^2$ in the interior to $F/2$ at either tip.
(c,d) The same bend at fixed $F$. The blue interval extends a distance $\ell$ on either side of $s=L/2$.
The dashed line is the local tangent. The orange arrows show $\fnr(s)$ from eq~\eqref{force} on the same scale.
As the interval widens, tangents on the two sides of the bend partially cancel, weakening and redirecting the force.}\label{geometry}\end{figure*}

We consider a single polymer of reference contour length $L$ in three dimensions. The position of a segment at contour coordinate $s$ and time $t$ is $\rr(s,t)$, and the local tangent is $\ttan=\partial_s\rr$. Following the Rouse description,\cite{Rouse1953} we take the friction per unit contour length, $\zeta$, to be uniform and neglect hydrodynamic interactions and excluded volume. The overdamped equation of motion is
\begin{equation}
 \zeta\partial_t\rr=-\kappa\partial_s^4\rr+\sigma\partial_s^2\rr+\fnr+\bm\xi .
 \label{motion}
\end{equation}
The bending rigidity $\kappa$ penalizes variations of the tangent along the backbone. The uniform tension $\sigma$ controls the mean-square local extension of the chain.\cite{Winkler2003} The nonreciprocal force density $\fnr$ depends on the instantaneous positions of the interacting segments. The thermal force $\bm\xi$ is Gaussian with zero mean and correlations
$\langle\xi_i(s,t)\xi_j(s',t')\rangle=2\zeta\kt\,\delta_{ij}\delta(s-s')\delta(t-t')$, where $T$ is the bath temperature.

The contour coordinate increases along the chain polarity. Two segments interact when their separation \emph{along the contour} is at most $\ell$. For $s<s'$, both forces point from $\rr(s)$ to $\rr(s')$ (\fref{geometry}a). We use a uniform coupling $f_0>0$ so that the cutoff and strength can be varied separately. Summing the forces on the segment at $s$ gives
\begin{equation}
 \fnr(s)=f_0\int_{\max(0,s-\ell)}^{\min(L,s+\ell)}
 \sgn(s'-s)\,[\rr(s')-\rr(s)]\,\dd s'.
 \label{force}
\end{equation}
Exchanging the two sites reverses both the sign factor and the displacement. The equal forces add, with the reaction taken up by the surroundings. Each segment receives such forces from all partners within range.  For a straight chain with unit tangent the force density has magnitude $F=f_0\ell^2$ in the interior. Fewer partners are available near a free end, reducing the force density to $F/2$ at the tip (\fref{geometry}b).

The dependence of the nonreciprocal force on chain conformation
can be understood by expressing the displacement vector between
two interacting segments in terms of the local tangent vectors,
$ \rr(s')-\rr(s)=\int_s^{s'}\ttan(u)\,\dd u.$
For a segment at least a distance $\ell$ from either end,
eq~\eqref{force} can then be written as (Section~S1)
\[
 \frac{\fnr(s)}{F}
 =
 \int_{-\ell}^{\ell}
 \frac{\ell-|b|}{\ell^2}
 \ttan(s+b)\,\dd b,
 \qquad \ell\leq s\leq L-\ell .
\]
The nonreciprocal force is thus proportional to a weighted
average of the tangent vectors within the interaction range,
with greater weight given to nearby segments. When the chain
is nearly straight over this range, the force reduces to
the local tangential driving force,
$\fnr(s)\simeq F\ttan(s)$ (\fref{geometry}c).
As the interaction range increases, variations in segment
orientation along the backbone can lead to partial cancellation
of the tangent contributions. Consequently, bending of the
chain can change both the magnitude and direction of the
nonreciprocal force even at fixed driving strength $F$
(\fref{geometry}d).

For a locally inextensible polymer, the tangent vector satisfies
$|\ttan(s,t)|=1$ at every point along the contour.
Following the Gaussian description of semiflexible
polymers,\cite{Winkler2003} we relax this local constraint
and impose a global constraint on the mean-square tangent,
\begin{equation}
 \frac{1}{L}\int_0^L
 \langle|\ttan(s)|^2\rangle\,\dd s=1 .
 \label{length}
\end{equation}
This approximation allows local fluctuations in segment
length while retaining a linear equation of motion.
The uniform tension $\sigma$ acts as a Lagrange multiplier
and is determined self-consistently from eq~\eqref{length}
for each steady state. Since the constraint applies to the
mean-square tangent, the instantaneous contour length and
its statistical average are both allowed to vary.

Both ends of the chain are free of external forces.
To recover the exponential decay of tangent correlations
characteristic of a semiflexible polymer over the entire
contour, including the chain ends, we introduce the end
elastic energy
$
 H_{\rm end}
 =
 \frac{K_{\rm e}}{2}
 \left[
 |\ttan(0)|^2+|\ttan(L)|^2
 \right].
$
With $K_{\rm e}=\Th/2$ and $\Th=3\kt$, the equilibrium tangent correlation
$\langle\ttan(s)\cdot\ttan(s')\rangle_0=e^{-|s-s'|/\lp}$ depends only on the contour separation.
The passive persistence length is $\lp=2\kappa/\Th$ and the corresponding tension is $\sigma_0=\Th/(2\lp)$ (Section~S1).
Here and below, the subscript 0 denotes the passive chain.
The mean-square tangent is therefore uniform along the
passive chain, including its ends. This choice provides
a homogeneous reference state for examining how
nonreciprocal interactions modify tangent correlations
along the contour. We use the passive persistence length
$\lp$ to characterize the bending rigidity independently
of the driving strength.

\subsection{Control Parameters and Steady-State Solution}

The dimensionless parameters are the bending rigidity $X=\lp/L$, the driving strength $P=FL^2/\Th$,
and the interaction range $h=\ell/L$, with $0<h\leq1/2$.
At fixed $L$ and $T$, $X$ controls the cost of curvature. Raising $P$ at fixed $h$ strengthens each interacting pair. When we increase $h$ at fixed $P$, we keep the speed $v_0=F/\zeta$ of a straight interior segment fixed. New partners enter and $f_0$ decreases as $\ell^{-2}$. The total force on a straight chain still varies as $FL(1-2h/3)\ttan$ because the end regions grow.

We determine the correlations of displacements relative to the center of mass, $\rr_{\cm}=L^{-1}\int_0^L\rr(s)\dd s$. We expand $(\rr-\rr_{\cm})/L$ in an orthonormal basis of internal modes on $0\leq s/L\leq1$. In units of $t_0=\zeta L^3/\Th$, let $M$ be the decay matrix and $C$ the covariance of mode amplitudes summed over the three Cartesian directions. Balancing relaxation against thermal excitation gives the stationary equation $MC+CM\T=2I$.\cite{Tian2026} We retain the full integral in eq~\eqref{force} and adjust $\sigma$ until eq~\eqref{length} holds. We require all internal decay rates to have positive real parts. Stability depends on the full dynamics, even when the tension becomes compressive. We keep the self-consistent tension fixed during each correlation measurement (Section~S2).

\subsection{Conformational and Dynamical Properties}

We characterize the conformation of the polymer by its end-to-end vector, $\Reevec=\rr(L)-\rr(0)$, and its squared radius of gyration, $R_g^2=L^{-1}\int_0^L|\rr(s)-\rr_{\cm}|^2\dd s$, where $\rr_{\cm}$ is the center-of-mass position. To quantify the effect of nonreciprocal interactions on chain dimensions, we compare each driven chain with a passive chain of the same reference contour length and bending rigidity and define
$\Delta_{R_g}=\Rg/\Rg_0-1$ and $\Delta_{R_e}=\Ree/\Ree_0-1$.
Since the radius of gyration measures the spatial extent of the entire chain, we use $\Delta_{R_g}>0$ and $\Delta_{R_g}<0$ to characterize swelling and contraction, respectively. The relative change in the mean-square end-to-end distance, $\Delta_{R_e}$, characterizes the separation of the chain ends. To understand how correlations between different segments contribute to these two measures of chain dimensions, we calculate the tangent correlation function $\calT(s,s')=\langle\ttan(s)\cdot\ttan(s')\rangle$. For a semiflexible Gaussian chain, this correlation reflects both local fluctuations in segment length and correlations between segment orientations.

The relaxation of the end-to-end vector involves both overall rotation and internal conformational changes, whereas fluctuations in the radius of gyration are insensitive to rigid-body rotation. We therefore characterize conformational relaxation using the normalized time autocorrelation functions of the end-to-end vector and the fluctuations in the squared radius of gyration, $\dg=R_g^2-\Rg$,
\begin{equation}
 g_e(t)=
 \frac{\langle\Reevec(t)\cdot\Reevec(0)\rangle}
 {\Ree},
 \qquad
 g_g(t)=
 \frac{\langle\dg(t)\dg(0)\rangle}
 {\langle(\dg)^2\rangle}.
 \label{memorydef}
\end{equation}
The integral correlation times $\tau_i=\int_0^\infty g_i(t)\,\dd t$ for $i=e,g$
measure the persistence of conformational fluctuations. The end-to-end vector can become anticorrelated with its initial orientation, in which case negative contributions to $g_e(t)$ reduce $\tau_e$. In contrast, the Gaussian statistics of the internal coordinates ensure that $g_g(t)$ remains nonnegative at all times (Section~S6). At fixed $P>0$, we express time in units of the traversal time $T_L=L/v_0=t_0/P$. When comparing different driving strengths, we normalize the correlation times by $t_0$ or by their corresponding passive values.

Nonreciprocal interactions can generate a net force on the polymer, allowing internal conformational fluctuations to contribute to center-of-mass diffusion. To characterize the magnitude and persistence of this force, we calculate the total nonreciprocal force,
$\Fnr(t)=\int_0^L\fnr(s,t)\,\dd s$, and its normalized autocorrelation
$g_F(t)=\langle\Fnr(t)\cdot\Fnr(0)\rangle/\langle|\Fnr|^2\rangle$.
The corresponding force correlation time is $\tau_F=\int_0^\infty g_F(t)\,\dd t$.
We measure long-time diffusion through $D=\lim_{t\to\infty}\langle|\rr_{\cm}(t)-\rr_{\cm}(0)|^2\rangle/(6t)$
and normalize it by the passive value $D_0=\kt/(\zeta L)$. The evaluation of the time correlation functions and their integrals is described in Sections~S6 and S8.

\section{Structure}
\subsection{Conformational Reversals Induced by Bending
Rigidity and Nonreciprocal Driving}
\begin{figure*}[!htbp]\centering
\includegraphics[width=\panelwidth]{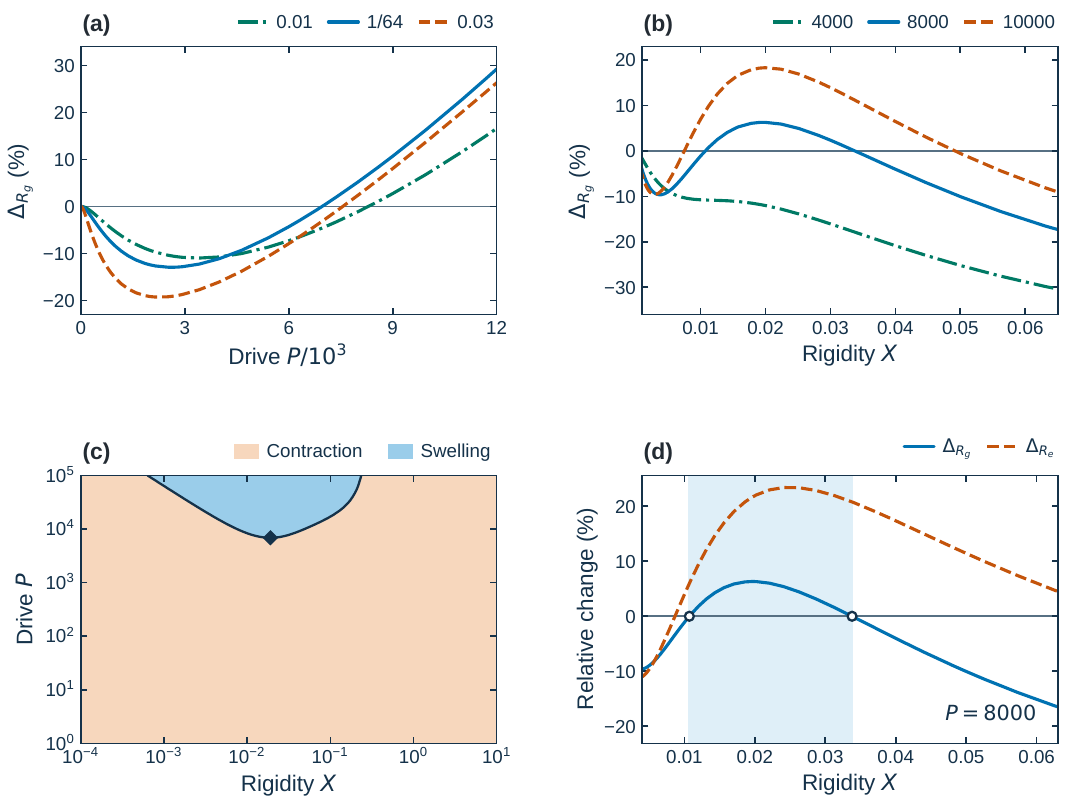}
\caption{\textbf{Chain dimensions at fixed range $h=1/8$.} (a) $\Delta_{R_g}$ versus $P$ at the indicated $X$ and (b) versus $X$ at the indicated $P$. (c) Conformational response map in the $X$--$P$ plane. The black contour marks $\Delta_{R_g}=0$ and the diamond its minimum $P$. (d) $\Delta_{R_g}$ and $\Delta_{R_e}$ versus $X$ at $P=8000$. Open circles and shading delimit the interval of swelling defined by $\Delta_{R_g}>0$.}\label{drive}\end{figure*}

Nonreciprocal interactions can either contract or swell a semiflexible polymer, depending on the interplay between bending rigidity and driving strength. At intermediate rigidity, increasing the driving strength induces a crossover from contraction to swelling. More remarkably, at a fixed driving strength, increasing the bending rigidity can reverse the conformational response twice. We first consider these effects at a fixed interaction range $h=1/8$.

The dependence of the mean-square radius of gyration on the driving strength is nonmonotonic (\fref{drive}a). At $X=1/64$, weak nonreciprocal driving reduces $\Rg$, with a maximum reduction of approximately $13\%$ at $P\simeq2.6\times10^3$. Further increasing the driving strength gradually restores the chain dimensions. Above $P\simeq7\times10^3$, the driven chain becomes larger than its passive counterpart, with $\Rg$ exceeding the passive value by $29\%$ at $P=12000$. Both the extent of contraction and the driving strength required to induce swelling depend on the bending rigidity.

The influence of bending rigidity on the conformational response is particularly pronounced at strong driving. At $P=4000$, nonreciprocal interactions favor contraction throughout the range of rigidities considered. At $P=8000$, however, swelling occurs over an intermediate range of bending rigidities, with contraction at both lower and higher rigidities (\fref{drive}b). Thus, increasing the bending rigidity successively changes the effect of nonreciprocal interactions from contraction to swelling and back to contraction. Throughout these two reversals, the absolute dimensions of both the driven and passive chains increase with bending rigidity (Figure~S1). The reversals arise because the driven chain expands more rapidly than the passive chain upon stiffening near the first crossing and more slowly near the second.

The combined dependence of $\Delta_{R_g}$ on bending rigidity and driving strength reveals a minimum driving strength for swelling (\fref{drive}c). The boundary separating contraction from swelling, defined by $\Delta_{R_g}=0$, reaches its minimum near $X=0.02$ and $P\simeq6.8\times10^3$. Chains of intermediate rigidity are therefore the most susceptible to swelling under nonreciprocal driving. As the driving strength increases, the swelling region extends toward both lower and higher bending rigidities. The internal modes remain stable across the entire swelling--contraction boundary examined here (Sections~S2 and S3), indicating that the conformational reversals occur within the stable steady state of the polymer.

Interestingly, the mean-square end-to-end distance and the mean-square radius of gyration can respond in opposite ways to nonreciprocal interactions (\fref{drive}d). At the second rigidity-induced reversal, where $\Rg$ recovers its passive value, $\Ree$ already exceeds its passive value by approximately $21\%$. A further increase in bending rigidity leads to a range in which the coil contracts while its ends remain farther apart than those of the passive chain. The two measures of chain dimensions differ in how they weight tangent correlations along the backbone. The mean-square end-to-end distance gives equal weight to all pairs of tangent vectors, whereas the mean-square radius of gyration gives greater weight to correlations in the chain interior. Their opposite responses suggest that nonreciprocal interactions redistribute conformational correlations along the backbone.

Since the nonreciprocal force depends on the orientations of segments within its interaction range, the extent of this redistribution should depend on the contour distance over which the force acts. We next examine how the interaction range influences the competition between swelling and contraction.

\FloatBarrier

\subsection{Interaction Range and the Distribution of
Nonreciprocal Forces}

\begin{figure*}[!htbp]\centering
\includegraphics[width=\panelwidth]{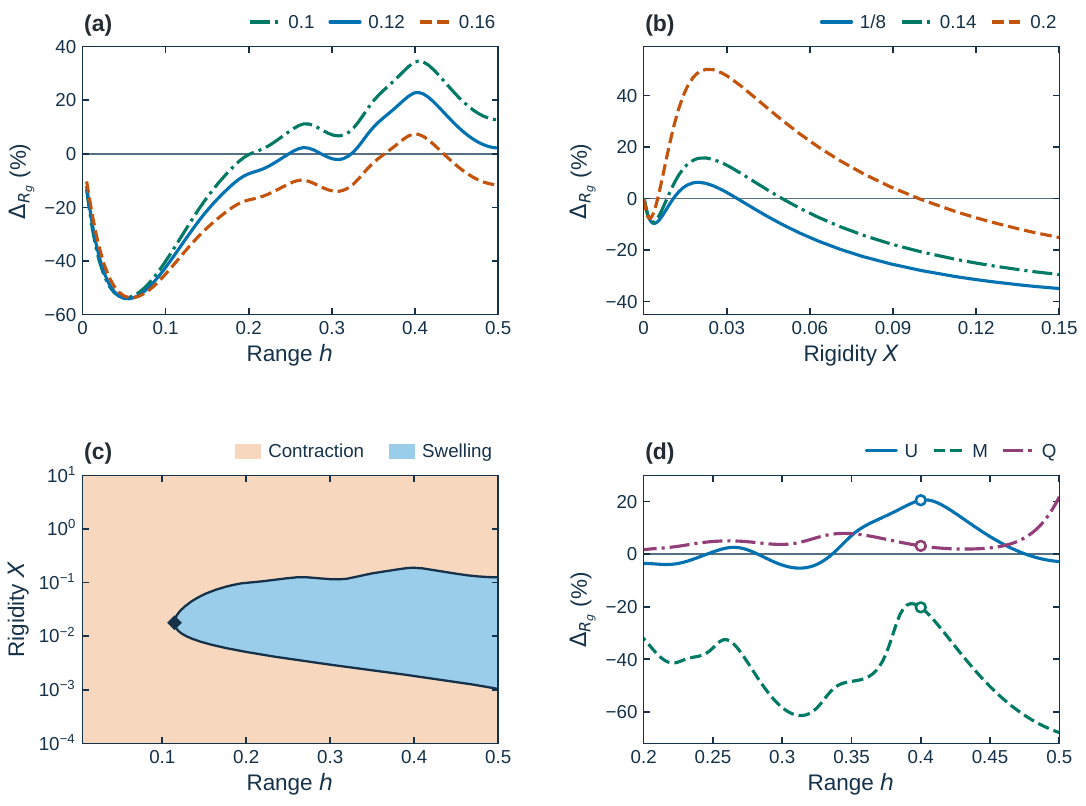}
\caption{\textbf{Influence of the interaction range and the
distribution of interaction distances on polymer conformation.}
(a) Relative change in the mean-square radius of gyration
$\Delta_{R_g}$ as a function of the interaction range $h$
for different bending rigidities $X$.
(b) Dependence of $\Delta_{R_g}$ on $X$ for different
interaction ranges.
(c) Conformational response map in the $h$--$X$ plane.
The solid line separates the swelling and contraction regions
($\Delta_{R_g}=0$), and the diamond indicates the minimum
interaction range for swelling.
Panels (a)--(c) correspond to $P=8000$ and uniform coupling.
(d) Dependence of $\Delta_{R_g}$ on $h$ for uniform (U),
intermediate-distance weighted (M), and quadratic (Q)
interaction profiles at $X=0.136$ and $P=12000$.
The open circles indicate $h=0.4$.
At each interaction range, the three profiles yield the same
propulsion speed of an interior segment and the same total
nonreciprocal force on a straight chain (Section~S3).}\label{reach}\end{figure*}

The interaction range introduces a characteristic contour
length over which nonreciprocal forces couple the orientations
of different segments. When this length is small compared
with the persistence length, the force on an interior segment
nearly follows the local tangent. In the limit of purely local
tangential driving, $\fnr=F\ttan$ throughout the chain, the
end elasticity adopted here ensures that the steady-state
conformational distribution remains identical to that of
the passive chain (Section~S1). At finite interaction ranges,
bending of the intervening backbone changes the relative
orientations of the interacting segments, while the free
ends restrict the number of available interaction partners.
The conformational response therefore depends on how far
the nonreciprocal interactions extend along the backbone.

Varying the interaction range alone can induce successive
reversals between contraction and swelling, even when the
bending rigidity and driving strength remain fixed
(\fref{reach}a). At $P=8000$, chains of all three rigidities
considered contract at short interaction ranges. For
$X=0.1$, increasing the interaction range eventually leads
to swelling, which persists up to $h=1/2$. For the stiffer
chain with $X=0.16$, swelling is confined to a narrow interval
at relatively large interaction ranges. A particularly
striking behavior emerges at the intermediate rigidity
$X=0.12$, where increasing the interaction range drives
the chain successively through contraction, swelling,
contraction, and a second regime of swelling.

The occurrence of multiple conformational reversals reflects
the nonmonotonic dependence of the swelling region on the
interaction range and bending rigidity. Increasing $h$
from $1/8$ to $0.2$ broadens the range of bending rigidities
over which nonreciprocal interactions induce swelling
(\fref{reach}b). At $P=8000$, swelling requires a minimum
interaction range of $h\simeq0.115$ (\fref{reach}c).
Beyond this threshold, the upper rigidity boundary of the
swelling region exhibits two distinct maxima. Consequently,
a chain of fixed bending rigidity can enter and leave the
swelling region several times as the interaction range
increases. The dependence of these swelling intervals on
the driving strength is presented in the $h$--$P$
conformational response map in Section~S3.

An increase in the interaction range changes both the
distribution of interacting segments along the backbone
and the total nonreciprocal force on a straight chain,
even when the propulsion speed of an interior segment
is held fixed. To isolate the influence of the distribution
of interaction distances, we compare three interaction
profiles that yield the same interior propulsion speed
and the same total force on a straight chain at each
interaction range (Section~S3).

The three interaction profiles produce markedly different
conformational responses (\fref{reach}d). At $X=0.136$,
$P=12000$, and $h=0.4$, a uniform interaction increases
the mean-square radius of gyration by approximately $21\%$.
Concentrating the interaction at intermediate contour
separations leads instead to a reduction of approximately
$20\%$, whereas a quadratic interaction profile produces
only a modest increase of $3\%$. Thus the conformational response can
reverse at fixed interior speed and total straight-chain force.

Even on a straight chain, the three profiles give different force densities near the free ends (Figure~S3b).
On a bent chain, the displacement vectors connecting
segments at different contour separations generally have
different orientations. Changing the interaction range
or the distribution of interaction distances therefore
changes how local bending fluctuations contribute to the
force on each segment. These observations raise a further
question: how do nonreciprocal interactions modify tangent
correlations at different contour separations, and how do
these changes determine whether the entire polymer
swells or contracts?

\FloatBarrier

\subsection{Tangent Correlations and the Physical Origin
of Conformational Reversals}

\begin{figure*}[!htbp]\centering
\includegraphics[width=\panelwidth]{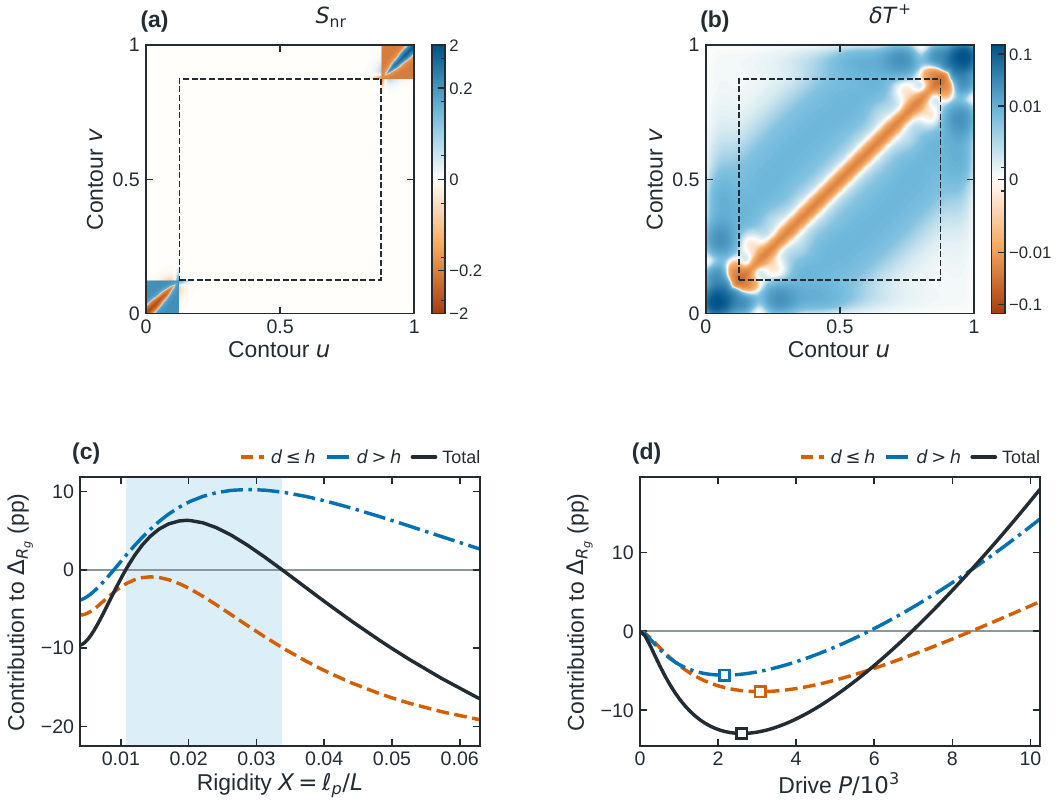}
\caption{\textbf{Tangential correlations and the physical
origin of conformational reversals.}
(a) Direct contribution of the nonreciprocal force to the
initial rate of change of the equilibrium tangent correlation
function and (b) steady-state change in tangent correlations
averaged over contour reversal (Section~S4).
Both panels correspond to $X=1/64$, $P=8000$, and $h=1/8$.
The dashed square identifies pairs of interior segments
for which the interaction range extends fully on both
sides of each segment. The color scales are linear near
zero and logarithmic at larger absolute values.
Contributions to the relative change in the mean-square
radius of gyration from segment pairs within
($d=|u-v|\leq h$) and beyond ($d>h$) the interaction
range as functions of (c) bending rigidity at $P=8000$
and (d) driving strength at $X=1/64$, both for $h=1/8$.
Contributions are expressed in percentage points (pp).
Black curves represent the total response,
$100\Delta_{R_g}$. Shaded regions indicate swelling,
and squares mark the minima of the corresponding curves.}\label{pairs}\end{figure*}

The conformational reversals described above raise a
fundamental question concerning the relation between
the range of nonreciprocal interactions and the range
of conformational correlations along a polymer.
Although the nonreciprocal force on each segment involves
only a finite portion of the backbone, chain connectivity
allows deformations to extend beyond the directly
interacting segments. A change in polymer dimensions
can therefore originate from changes in correlations
over contour distances considerably larger than the
interaction range.

To establish the connection between segment correlations
and polymer dimensions, we express the mean-square
end-to-end distance and the mean-square radius of
gyration in terms of the tangent correlation function.
Introducing the dimensionless contour coordinates
$u=s/L$ and $v=s'/L$, with $u<v$, we obtain
\begin{equation}
 \begin{pmatrix}
 \Ree/L^2\\[2pt]
 \Rg/L^2
 \end{pmatrix}
 =
 2\int_0^1\!\dd u\int_u^1\!\dd v\,
 \begin{pmatrix}
 1\\[2pt]
 u(1-v)
 \end{pmatrix}
 \calT(Lu,Lv).
 \label{weight}
\end{equation}
The mean-square end-to-end distance gives equal weight
to the correlations between all pairs of tangent vectors.
The radius of gyration, by contrast, measures the average
spatial separation of segments throughout the chain.
A given pair of tangent vectors contributes to this
separation only through subchains containing both
contour positions, giving rise to the weight $u(1-v)$
in eq~\eqref{weight}. Consequently, correlations between
segments near the chain ends contribute less to the
radius of gyration than to the end-to-end distance.

This difference in weighting explains how the chain
ends can move farther apart while the coil contracts.
At $X=0.136$, $P=12000$, and $h=0.31$, changes in
tangent correlations between segments separated by
more than half the chain length contribute approximately
57 percentage points to $\Delta_{R_e}$ but only
7 percentage points to $\Delta_{R_g}$. The enhanced
correlations at large contour separations are sufficient
to increase the end-to-end distance, whereas the loss
of correlations at shorter separations dominates the
change in the radius of gyration (Table~S1).

To understand how finite-range interactions modify
correlations throughout the chain, we first consider
the response of an equilibrium polymer immediately
after the nonreciprocal driving is switched on.
Two interior segments, each farther than $\ell$ from
either end, interact with neighboring segments over
identical contour intervals. Since the equilibrium
tangent correlation depends only on contour separation,
the contributions from the motion of the two segments
to the initial change in their correlation cancel
exactly at the passive tension (Section~S4).
Near the free ends, the absence of interaction partners
on one side of the backbone breaks this cancellation.
The direct effect of the nonreciprocal force on the
initial rate of change of tangent correlations is
therefore confined to pairs involving at least one
segment within a distance $\ell$ of a chain end
(\fref{pairs}a).

The initial changes in tangent correlations have
opposite signs at positions related by reversal of
the chain contour. Since both weighting functions
in eq~\eqref{weight} are invariant under contour
reversal, these contributions cancel upon integration.
Consequently, the nonreciprocal force can modify
local conformational correlations to first order in
the driving strength without producing a corresponding
first-order change in either global chain dimension.

A qualitatively different distribution of conformational
correlations develops in the steady state
(\fref{pairs}b). Changes in tangent correlations extend
deep into the chain interior and involve segments
separated by distances well beyond the interaction
range. The elastic coupling between neighboring
segments transmits conformational changes along
the backbone. These changes, in turn, modify the
nonreciprocal forces acting on other segments through
their dependence on the instantaneous chain
conformation. The combined action of chain elasticity
and conformation-dependent driving thus extends the
influence of the free ends throughout the polymer.

The importance of these induced correlations is
particularly evident at $X=1/64$, $P=8000$, and
$h=1/8$. The mean-square radius of gyration increases
by approximately $5.2\%$ relative to the passive chain.
Of this increase, 4.75 percentage points arise from
pairs of interior segments separated by more than
the interaction range. Both segments of each pair
have a full set of interaction partners, yet they
do not interact directly with one another. Thus,
more than $90\%$ of the net swelling in this case
can be attributed to changes in correlations between
such indirectly coupled segments.

To quantify the competition between conformational
changes at different contour separations, we decompose
the relative change in the mean-square radius of
gyration as $\Delta_{R_g}=\Delta_{R_g}^{\rm short}+\Delta_{R_g}^{\rm long}$,
where $\Delta_{R_g}^{\rm short}$ and
$\Delta_{R_g}^{\rm long}$ denote the contributions
from changes in tangent correlations at contour
separations $|s-s'|\leq\ell$ and $|s-s'|>\ell$,
respectively. Both contributions are evaluated
from eq~\eqref{weight} using the difference between
the driven and passive tangent correlation functions
and are normalized by the passive mean-square
radius of gyration.

The competition between these two contributions
accounts for the double conformational reversal
induced by bending rigidity (\fref{pairs}c).
For a relatively flexible chain at $X=1/128$,
both short- and long-range correlations contribute
to contraction. As the bending rigidity increases,
the contribution from correlations beyond the
interaction range becomes positive and eventually
outweighs the loss of correlations at shorter
separations. The polymer consequently swells over
an intermediate range of bending rigidities.
Upon further stiffening, the reduction in short-range
correlations again dominates the conformational
response. At $X=1/16$, for example, short-range
correlations contribute approximately $-19$
percentage points to $\Delta_{R_g}$, whereas
long-range correlations still contribute nearly
$+3$ percentage points. The polymer therefore
contracts despite the persistence of enhanced
correlations at large contour separations.

The different responses of short- and long-range
correlations to bending rigidity originate from
the dependence of bending elasticity on the
wavelength of conformational fluctuations and
the global constraint on chain extension.
For a deformation of wave number $q$ and fixed
amplitude, the bending energy increases as
$\kappa q^4$, whereas its contribution to the
mean-square tangent scales as $q^2$.
Increasing the bending rigidity therefore suppresses
short-wavelength fluctuations particularly strongly.
To maintain the global constraint in
eq~\eqref{length}, the passive tension decreases,
allowing fluctuations of longer wavelengths
to increase in amplitude.

Near the first conformational reversal, this reduction
in tension favors the expansion of the driven chain
more strongly than that of the passive chain.
Changes in correlations beyond the interaction range
account for approximately three-quarters of the
difference between their rates of expansion with
increasing rigidity. Near the second reversal,
the contributions associated with the reduction
in passive tension largely cancel between short
and long contour separations. The increased bending
energy then dominates the difference in the rates
of expansion of the two chains (Section~S5).
The two reversals thus reflect changes in the
relative importance of bending elasticity and
the redistribution of conformational fluctuations
under the global constraint.

The nonmonotonic dependence of polymer dimensions
on driving strength can be understood in terms
of the same competition between correlations
at different contour separations (\fref{pairs}d).
At weak driving, both contributions favor contraction.
With increasing driving strength, correlations beyond
the interaction range begin to recover while the
short-range contribution becomes increasingly
negative. At the minimum of $\Rg$, both contributions
are still negative, but their derivatives with respect
to $P$ cancel. Further increasing the driving strength
enhances long-range correlations sufficiently to
induce swelling.

This difference in the response to driving arises
from the dependence of the nonreciprocal force on
the instantaneous conformation of the polymer.
An incremental increase in driving strength acting
on the passive correlations favors contraction at
both short and long contour separations. Its action
on correlations already modified by the driving,
however, favors expansion. The latter contribution
first becomes dominant at separations beyond the
interaction range (Table~S4), accounting for the
earlier recovery of long-range correlations and
the subsequent reversal of the conformational
response.

The interaction range provides a further means of
controlling the relative contributions of different
length scales. Since the nonreciprocal force involves
a weighted average of tangent vectors, increasing
the interaction range enhances the cancellation
of contributions from short-wavelength bending
fluctuations. Tangent vectors associated with
long-wavelength deformations can remain correlated
over the same interval and contribute coherently
to the force. The resulting redistribution of
conformational fluctuations also changes the
self-consistent tension, thereby affecting the
entire chain. At $X=0.136$, $P=12000$, and
$h\simeq0.28$, for example, allowing the tension
to adjust reverses the sign of the derivative of
$\Delta_{R_g}$ with respect to $h$ compared with
the response at fixed tension (Section~S5).

These results identify a common physical origin
of the conformational reversals induced by bending
rigidity, driving strength, and interaction range.
Chain connectivity allows finite-range nonreciprocal
interactions to modify correlations over much
larger contour distances. The resulting changes
in short- and long-range correlations can make
opposing contributions to the dimensions of the
polymer. Their relative magnitudes determine
whether the chain swells or contracts.

\FloatBarrier

\section{Dynamics}

\subsection{Conformational Relaxation and Irreversible
Mode Coupling}

\begin{figure*}[!htbp]\centering
\includegraphics[width=\panelwidth]{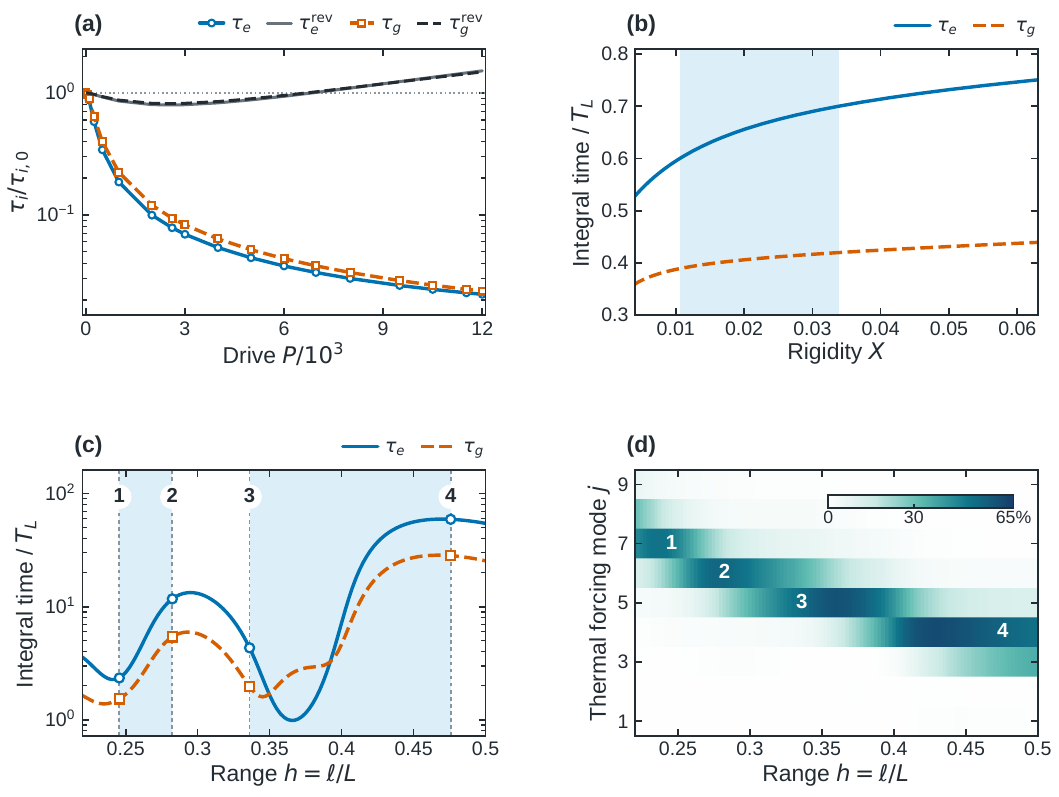}
\caption{\textbf{Conformational relaxation and the influence
of irreversible mode coupling.}
(a) Integral correlation times of the end-to-end vector
and fluctuations in the squared radius of gyration as
functions of the driving strength at $X=1/64$ and $h=1/8$.
Results for the driven chains and their reversible references
are normalized by the corresponding passive correlation
times. Each reversible reference has the same steady-state
conformational distribution as the corresponding driven
chain. Dependence of the two correlation times on
(b) bending rigidity at $P=8000$ and $h=1/8$ and
(c) interaction range at $X=0.136$ and $P=12000$.
Correlation times in (b) and (c) are expressed in units
of $T_L$. Shaded regions indicate conformational swelling.
The numbered vertical lines in (c) identify four interaction
ranges at which the chains have identical mean-square
radii of gyration.
(d) Relative contributions of thermal fluctuations in
individual passive elastic modes $j$ to the integral
correlation time of the end-to-end vector along the
parameter path in (c). Numbers indicate the mode with
the largest contribution at each of the four states.}\label{memory}\end{figure*}

In an equilibrium Gaussian polymer, the amplitudes of
conformational fluctuations and their relaxation times
are governed by the same elastic modes. Large-scale
deformations generally exhibit the largest fluctuation
amplitudes and retain their memory for the longest times.
The conformational reversals induced by nonreciprocal
interactions therefore raise a natural question.
Does a polymer that swells under increasing nonreciprocal
driving also retain its conformational memory for longer?

We find that increasing the driving strength continuously
shortens the conformational memory of the polymer, even
as the chain undergoes a crossover from contraction to
swelling (\fref{memory}a). Both the integral correlation
time of the end-to-end vector, $\tau_e$, and that of
the fluctuations in the squared radius of gyration,
$\tau_g$, decrease throughout the range of driving
strengths considered. At $X=1/64$, $h=1/8$, and
$P=8000$, the mean-square radius of gyration exceeds
its passive value by $5.2\%$, whereas both correlation
times decrease to approximately $3\%$ of their
respective passive values. The simultaneous reduction
of $\tau_e$ and $\tau_g$ shows that the accelerated
loss of conformational memory extends beyond changes
in the overall orientation of the chain and also
involves fluctuations in its dimensions.

Increasing the bending rigidity at fixed driving
strength has a different effect on conformational
relaxation. Both correlation times increase smoothly
with bending rigidity through the two successive
reversals between contraction and swelling
(\fref{memory}b). The corresponding correlation times
of the passive chain, however, increase more rapidly
with rigidity. Consequently, the relative reduction
in conformational memory induced by nonreciprocal
driving becomes more pronounced as the chain stiffens
(Figure~S6a). The reversals in the conformational
response are thus accompanied by neither reversals
nor abrupt changes in the rigidity dependence of
the correlation times.

The influence of the interaction range further illustrates
the distinction between polymer dimensions and
conformational memory. At fixed bending rigidity and
driving strength, both $\tau_e$ and $\tau_g$ exhibit
successive maxima and minima as the interaction range
increases (\fref{memory}c). This nonmonotonic behavior
allows us to compare chains with identical dimensions
but different interaction ranges. At $X=0.136$ and
$P=12000$, we identify four values of $h$ for which
$\Delta_{R_g}=0$ (Figure~S2b). Since all four chains
have the same reference contour length and bending
rigidity, they have identical mean-square radii of
gyration. Nevertheless, both correlation times increase
from state 1 to state 2, decrease from state 2 to
state 3, and increase again from state 3 to state 4.
The end-to-end vector retains its memory approximately
25 times longer in state 4 than in state 1, while
the corresponding correlation times of the size
fluctuations differ by a factor of 18 (Table~S5).

Chains with the same radius of gyration can still
differ in their internal conformational correlations.
An important question is therefore whether the
reduction in conformational memory can be explained
entirely by changes in the steady-state distribution
of polymer conformations. Nonreciprocal interactions
also drive irreversible motion in conformation space,
which can modify the rate at which the polymer loses
memory of its initial configuration.

To separate these two effects, we construct a reversible
reference system for each driven chain that preserves
its entire steady-state conformational distribution.
In the dimensionless representation introduced in
Section~II, the relaxation matrix of the reversible
reference is $M_{\rm rev}=C^{-1}$,
where $C$ is the steady-state covariance matrix of
the internal coordinates of the driven chain.
With the same friction and thermal noise, this choice
eliminates the stationary probability current in
conformation space while preserving all equal-time
conformational correlations (Section~S7).
The driven chain and its reversible reference thus
have identical chain dimensions, tangent correlations,
and fluctuation amplitudes of all principal
conformational modes. Differences in their relaxation
dynamics arise from the irreversible coupling between
these modes.\cite{Tian2026,Duncan2016}

The comparison reveals that changes in the steady-state
conformational distribution alone would actually
increase the conformational memory of the swollen
chain. At $P=8000$ in \fref{memory}a, both correlation
times of the reversible reference are approximately
$10\%$ longer than those of the passive chain.
In the presence of irreversible mode coupling, however,
both correlation times fall to approximately $3\%$
of their passive values. The rapid loss of conformational
memory under nonreciprocal driving therefore originates
predominantly from the irreversible dynamics of the
internal modes.

The physical mechanism can be understood by considering
the relaxation of a large-scale deformation of the
polymer. As the backbone bends, the relative positions
of interacting segments change, giving rise to different
nonreciprocal velocities along the contour. These
velocities couple the large-scale deformation to other
internal motions. In the reversible reference, the
principal modes of the conformational covariance relax
independently, with the mode of largest variance
retaining its memory for the longest time.
Nonreciprocal interactions generate a stationary
probability current that couples these modes. When
each principal coordinate is normalized by its
root-mean-square fluctuation amplitude, this current
rotates a deformation away from its initial direction
in conformation space. Components along modes of
smaller variance then relax more rapidly under the
reversible part of the dynamics. Through this coupling,
a large-scale deformation can lose its memory rapidly
while maintaining a large steady-state fluctuation
amplitude.

The dominant role of this mechanism can be demonstrated
directly for the four chains of identical size in
\fref{memory}c. In each case, the principal mode with
the largest variance accounts for more than $98\%$
of the mean-square end-to-end distance. Suppressing
only the irreversible coupling of this mode to the
remaining principal modes restores both $\tau_e$
and $\tau_g$ to within $0.03\%$ of their respective
reversible values (Figure~S5b). All equal-time
conformational correlations remain unchanged in
this comparison. The loss of conformational memory
is therefore controlled primarily by the coupling
of the dominant large-scale deformation to faster
internal motions.

The coupling between different internal modes also
raises the question of which length scales of thermal
fluctuations contribute most strongly to large-scale
conformational relaxation. To address this question,
we resolve the thermal forces into the elastic modes
of the passive chain, each of which is subjected to
independent thermal noise of equal intensity.
As the interaction range increases from state 1 to
state 4, the largest individual contribution to
$\tau_e$ shifts successively from mode 7 to modes
6, 5, and 4 (\fref{memory}d). Despite the change in
mode number, the wavelengths of the oscillatory
components of these modes remain close to the
interaction range, varying between approximately
$1.1\ell$ and $1.3\ell$.

The displacement fluctuations observed on the scale
of the entire coil are dominated by much longer
wavelengths. When the polymer displacement is
expressed in the same passive elastic basis, the
squared autocorrelation of the lowest internal mode
alone accounts for $71$--$88\%$ of the integral
correlation time of the size fluctuations (Table~S6).
Thus, thermal fluctuations on the scale of the
nonreciprocal interaction can make a substantial
contribution to the memory of conformational
deformations extending over the entire polymer.

The shift in the dominant wavelength of the thermal
forcing alone does not account for the nonmonotonic
dependence of the correlation times on the interaction
range. At fixed driving strength, increasing the
interaction range introduces interactions between
more distant segments while reducing the coupling
strength between segments already within range.
Both changes modify the conformational fluctuations
and the self-consistent tension. Between states 2
and 3, the direct contributions of these two changes
to the correlation times nearly cancel, and the
adjustment of the tension shortens both $\tau_e$
and $\tau_g$. Between states 1 and 2 and between
states 3 and 4, the additional interactions with
more distant segments increase both correlation
times sufficiently to outweigh the remaining
contributions (Figure~S7).

Although the two correlation times exhibit similar
trends, they characterize different aspects of
conformational relaxation. A reversal of the
end-to-end vector can produce a negative contribution
to its time correlation function while leaving the
instantaneous coil size unchanged. Such reversals
reduce the integral correlation time of the
end-to-end vector even when fluctuations in the
radius of gyration remain strongly correlated.

\FloatBarrier

\subsection{Center-of-Mass Diffusion and the Role of
Chain-End Fluctuations}

In the passive Rouse model, the translational diffusion
coefficient of a polymer with uniform local friction is
independent of its internal conformational dynamics.
Nonreciprocal interactions introduce a coupling between
internal motion and translation through the net force
generated by the instantaneous conformation of the chain.
An important question is whether the accelerated loss of
conformational memory under nonreciprocal driving is
accompanied by enhanced center-of-mass diffusion.

\begin{figure*}[!htbp]\centering
\includegraphics[width=\panelwidth]{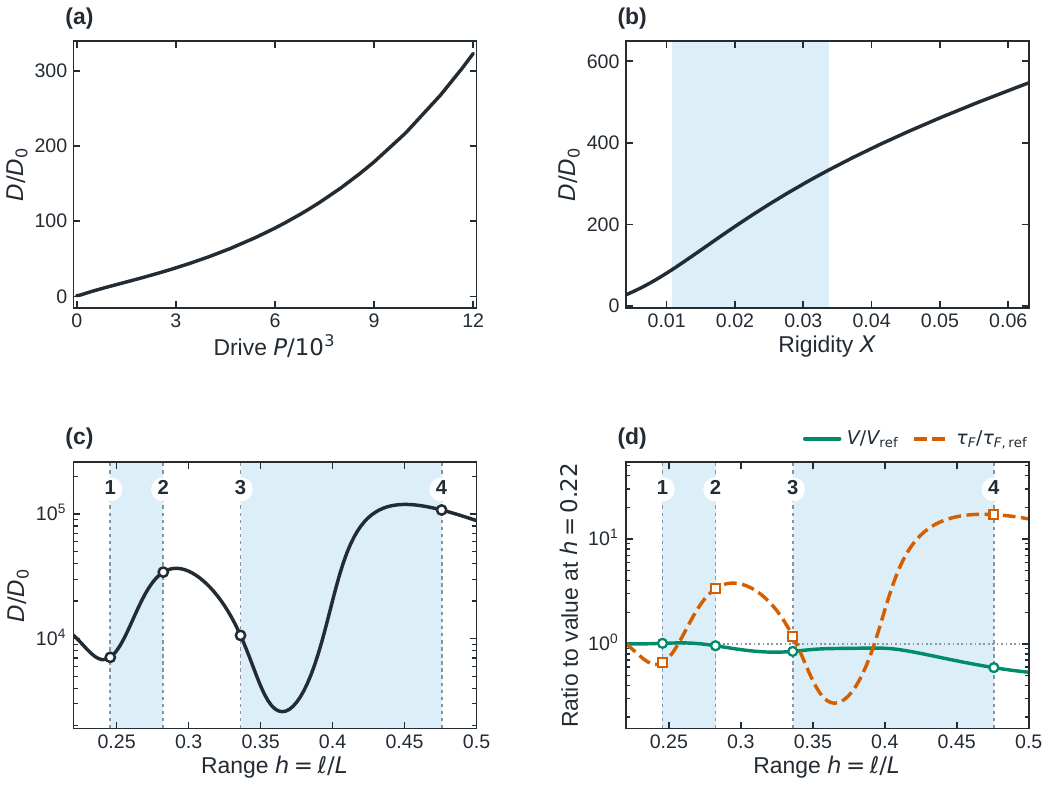}
\caption{\textbf{Center-of-mass diffusion and the magnitude
and persistence of the net propulsive force.}
Normalized long-time diffusion coefficient $D/D_0$ as a
function of (a) driving strength at $X=1/64$ and $h=1/8$,
(b) bending rigidity at $P=8000$ and $h=1/8$, and
(c) interaction range at $X=0.136$ and $P=12000$.
(d) Dependence of the dimensionless mean-square
propulsive force
$V=\langle|\Fnr|^2\rangle/(F^2L^2)$
and the force correlation time $\tau_F$ on the
interaction range under the same conditions as in (c).
Both quantities are normalized by their respective
values at $h=0.22$.
Shaded regions in (b)--(d) indicate conformational
swelling. Symbols and vertical lines in (c) and (d)
identify the four chains with identical mean-square
radii of gyration in \fref{memory}c.}\label{diff}\end{figure*}

The dependence of the long-time diffusion coefficient
on driving strength and bending rigidity reveals two
distinct relationships between conformational relaxation
and translational motion. Increasing the driving strength
enhances diffusion while shortening both conformational
correlation times (\fref{diff}a). Increasing the bending
rigidity also enhances diffusion, even though the chain
retains its conformational memory for longer
(\fref{diff}b). Moreover, the diffusion coefficient
varies nonmonotonically with the interaction range
(\fref{diff}c). These observations indicate that the
rate of conformational relaxation alone cannot determine
the enhancement of translational diffusion.

To understand which conformational fluctuations contribute
to translational diffusion, we first examine how the
nonreciprocal forces distributed along the backbone
combine to produce a net force on the polymer.
Consider all pairs of segments separated by a fixed
contour distance $b$. For uniform coupling, each
interior segment enters the sum of relative displacement
vectors twice, once as the segment of larger contour
coordinate and once as that of smaller contour coordinate.
The two contributions cancel exactly, leaving only
the contributions from two regions of length $b$
adjacent to the chain ends. Integrating over all
interaction distances up to $\ell$ yields the total
nonreciprocal force (Section~S8),
\begin{equation}
 \Fnr=F\Rh,\qquad
 \Rh=2\int_0^1(1-z)
 [\rr(L-\ell z)-\rr(\ell z)]\,\dd z .
 \label{endforce}
\end{equation}
Thus, although nonreciprocal interactions act throughout
the polymer, the instantaneous net propulsive force
is determined entirely by the relative displacement
of two end regions, each extending a contour distance
$\ell$ into the chain.

The vector $\Rh$ connects the weighted mean positions
of the two end regions, with the largest weights assigned
to the terminal segments (Figure~S8d). In the limit
of short-range interactions, $\Rh$ approaches the
end-to-end vector $\Reevec$, recovering the familiar
relation between tangential propulsion and chain
extension.\cite{PhilippsLinear2022}
At finite interaction ranges, however, the motion
of an individual chain end need not represent the
motion of the entire adjacent region. A large displacement
of a terminal segment can have little influence on
the net force if the neighboring segments remain
nearly stationary. Conversely, even a large-scale,
long-lived deformation contributes little to propulsion
if it displaces the two end regions in the same direction
by comparable amounts. The relative motion of these
regions therefore selects the conformational fluctuations
that contribute to translational diffusion.

For uniform local friction, the thermal noise driving
the center of mass is statistically independent of
the noise associated with the internal conformational
degrees of freedom. The contribution of nonreciprocal
interactions to the long-time diffusion coefficient
can then be expressed in terms of the autocorrelation
of the net propulsive force.\cite{Tian2026}
Combining this relation with eq~\eqref{endforce}
gives
\begin{equation}
 D-D_0
 =
 \frac{F^2\langle|\Rh|^2\rangle\,\tau_F}
 {3(\zeta L)^2}.
 \label{diffusion}
\end{equation}
Equation~\eqref{diffusion} establishes a direct
connection between chain-end fluctuations and
translational diffusion. The mean-square separation
of the two end regions determines the magnitude
of the propulsive force at a given driving strength,
while the temporal correlations of their relative
displacement determine its persistence. Both properties
contribute to the enhancement of diffusion.

The increase in diffusion with bending rigidity arises
primarily from the enhanced spatial separation of
the two end regions. As the chain stiffens, bending
fluctuations are suppressed and the chain becomes
more extended, increasing the mean-square propulsive
force. Between $X=1/128$ and $X=1/16$ in
\fref{diff}b, the mean-square force increases by
a factor of $7.7$, whereas its correlation time
increases by only $22\%$. The magnitude of the
propulsive force therefore accounts for most of
the rigidity-induced enhancement of diffusion.

Increasing the driving strength also enhances diffusion
primarily through the increase in the mean-square
propulsive force, despite the accompanying loss
of conformational memory. For example, increasing
$P$ by $44\%$ from $P=8000$ in \fref{diff}a
increases the mean-square propulsive force by a
factor of $2.7$, while reducing its correlation
time by approximately $25\%$ when expressed in
a common time unit (Table~S7). The increase in
force magnitude more than compensates for the
reduction in force persistence. Thus, increasing
the driving strength and increasing the bending
rigidity enhance diffusion through a common increase
in the mean-square propulsive force, despite their
opposite effects on conformational relaxation.

A different mechanism emerges when the interaction
range is varied at fixed driving strength and bending
rigidity (\fref{diff}d). Changing the interaction
range changes the portion of the backbone contributing
to each end region and hence the conformational
fluctuations that determine the net propulsive force.
The four chains with identical mean-square radii
of gyration provide a particularly instructive
comparison. Among these chains, state~4 has the
smallest mean-square propulsive force but the
largest diffusion coefficient.

The origin of this behavior lies in the persistence
of the relative displacement of the two end regions.
From state~1 to state~4, the mean-square propulsive
force decreases by approximately $41\%$, whereas
its correlation time increases by nearly a factor
of $26$. In state~1, the force autocorrelation
decays rapidly and becomes transiently negative,
indicating a tendency for the direction of propulsion
to reverse. In state~4, the force remains positively
correlated over many traversal times (Figure~S8c).
The resulting increase in force persistence more
than compensates for the reduction in force magnitude,
leading to an approximately fifteenfold enhancement
of the diffusion coefficient between two polymers
of identical mean-square radius of gyration.

These results demonstrate that the contribution
of conformational fluctuations to polymer diffusion
depends on both their spatial distribution along
the backbone and their temporal persistence.
For finite-range nonreciprocal interactions, the
relative displacement of the two end regions provides
the direct link between internal conformational
dynamics and center-of-mass motion. Consequently,
a polymer can diffuse more rapidly even when its
mean-square propulsive force decreases, provided
that the direction of propulsion persists for
a sufficiently long time.

\FloatBarrier

\section{Discussion and Conclusions}

Chain connectivity plays a central role in determining
how nonreciprocal interactions influence the conformation
and dynamics of a polymer. For an isolated pair of
identical segments, equal forces acting in the same
direction translate the pair without changing its
separation. Along a polymer backbone, however, each
segment interacts with several others, and the relative
orientations of these segments depend on the instantaneous
chain conformation. Bending of the backbone therefore
generates differences in the velocities of neighboring
segments, while the free ends break the symmetry of
the distribution of interaction partners. For the
uniform coupling considered here, the initial changes
in equilibrium tangent correlations originate near
the chain ends. Through chain connectivity and the
dependence of the nonreciprocal forces on segment
positions, these changes extend into the chain interior.
Consequently, interactions of finite contour range
can modify conformational correlations over distances
comparable to the entire chain length.

The spatial distribution of these induced correlations
determines whether the polymer swells or contracts.
Bending elasticity suppresses short-wavelength
deformations, whereas the interaction range controls
the averaging of segment orientations along the
backbone. Together with the constraint on chain
extension, these two effects redistribute conformational
fluctuations over different contour length scales.
At intermediate rigidity, enhanced tangent correlations
between segments beyond the interaction range can
outweigh the loss of correlations at shorter separations.
Further stiffening can reverse this balance, even
as the absolute dimensions of the chain continue
to increase. The same spatial redistribution of
correlations also explains why the chain ends can
move farther apart while the coil contracts, a
behavior previously observed in polymers with
spatially modulated activity.\cite{Malgaretti2026}
Here this behavior emerges with a uniform interaction
strength along the backbone. The sensitivity of
the conformational response to the distribution
of interaction distances further illustrates the
importance of the length scales over which segment
motions are coupled.

The temporal evolution of conformational fluctuations
reveals a further consequence of nonreciprocity.
In an equilibrium Gaussian polymer with uniform
local friction, the elastic modes with the largest
fluctuation amplitudes also have the longest relaxation
times. Nonreciprocal interactions allow a large-scale
deformation to retain a large fluctuation amplitude
while losing memory of its initial configuration
rapidly. The comparison with a reversible polymer
of identical conformational statistics identifies
irreversible coupling between internal modes as
the origin of this behavior. The stationary probability
current in conformation space couples the dominant
large-scale deformation to faster internal motions,
shortening its memory without requiring a reduction
in its fluctuation amplitude. Probability currents
between deformation modes have also been observed
in fluctuating biological filaments.\cite{Battle2016,Gladrow2016}
The present results provide a physical interpretation
of the relation between conformational memory and
irreversible dynamics established in our earlier
theory.\cite{Tian2026} In particular, thermal
fluctuations with wavelengths comparable to the
interaction range can contribute substantially to
the relaxation of deformations extending over the
entire coil.

The influence of internal motion on translational
diffusion depends on which conformational fluctuations
generate a net force on the polymer. Enhanced diffusion
has been observed in active polymers even when the
chain adopts a compact conformation.\cite{Bianco2018}
In models with temporally correlated active forces,
the persistence of the driving provides an additional
time scale for polymer
motion.\cite{Vandebroek2015,Eisenstecken2016,
Eisenstecken2017,Eisenstecken2022}
In the present model, the thermal noise is white,
and the persistence of the propulsive force emerges
from the conformational dynamics of the polymer
itself. For local tangential propulsion, the net
force is proportional to the end-to-end
vector.\cite{PhilippsLinear2022}
Finite-range interactions extend this relation to
the relative displacement of two end regions.
A deformation that changes the coil dimensions can
contribute little to translation if the two end
regions move together. Conversely, a persistent
relative displacement of these regions can strongly
enhance diffusion even when the mean-square propulsive
force decreases. The distinction between the memory
of the overall conformation and the memory of the
propulsive force explains why faster conformational
relaxation can coexist with either an increase or
a decrease in force persistence.

The present results also suggest how the relation
between internal fluctuations and translational
diffusion can be tested independently. With the
interaction range, driving strength, and local
friction determined independently, measurements
of backbone trajectories provide both the variance
and the correlation time of the relative displacement
of the two end regions. Equation~\eqref{diffusion}
then predicts the long-time diffusion coefficient
without fitting the center-of-mass motion. Such a
comparison would complement approaches based on
the translational mode of nonreciprocal Rouse
chains.\cite{Apaza2026}
The quantitative boundaries between swelling and
contraction depend on the interaction profile and
the treatment of chain extensibility. Previous
studies have demonstrated the sensitivity of active
polymer conformations to the distribution of activity
along the chain,\cite{Osmanovic2018,Vatin2024}
bond elasticity and end conditions,\cite{Winkler2025}
steric interactions,\cite{Isele2015} and hydrodynamic
interactions.\cite{Martin2020,Steijn2024}
Extending the present analysis to locally inextensible
chains would help establish how much of the
conformational response originates from changes
in segment orientation alone and how much depends
on the redistribution of local extension.

In conclusion, finite-range nonreciprocal interactions
establish a connection between conformational
fluctuations on the scale of the interaction and
the large-scale properties of a semiflexible polymer.
The spatial correlations of these fluctuations
determine the dimensions of the coil, their
irreversible coupling governs the loss of
conformational memory, and the magnitude and
persistence of their contribution to the motion
of the chain ends determine the enhancement of
translational diffusion. These different aspects
of the same conformational dynamics allow a polymer
to swell while losing its conformational memory
more rapidly and to diffuse faster under a weaker
but more persistent propulsive force. Understanding
the collective consequences of nonreciprocal
interactions therefore requires consideration of
both the length scales over which conformational
fluctuations are correlated and the time scales
over which these correlations persist.

\section*{Supporting Information}
Passive chain dimensions and free-end forces, steady correlations and tension, the $h$--$P$ conformational response map, matched propulsion profiles, contributions of tangent pairs to coil size, conformational relaxation at fixed covariance, thermal excitation of bending modes, and the motion of the end regions that drives diffusion (PDF).

\begin{acknowledgments}
This work was supported by the National Natural Science Foundation of China (Grant No. 22573069).
\end{acknowledgments}

\section*{Data Availability}
The data supporting the findings of this study are available from the corresponding author upon request.

\FloatBarrier
\normalsize\setstretch{1.14}

\end{document}